\documentclass[aps,prd,reprint,twocolumn,superscriptaddress,showpacs]{revtex4-2}
\usepackage{float}
\usepackage{booktabs}
\usepackage{siunitx}
\usepackage{graphicx}
\usepackage{mathrsfs}
\usepackage{bm}
\usepackage{amsmath}
\usepackage{dcolumn}
\usepackage{epstopdf}
\usepackage{dsfont}
\usepackage{amssymb}
\usepackage{tabularx}
\usepackage{array}
\usepackage{float}
\usepackage{color}
\usepackage{epstopdf}
\usepackage{mathrsfs}
\usepackage[colorlinks,linkcolor=blue,anchorcolor=blue,citecolor=blue,urlcolor=blue]{hyperref}
\usepackage{hyperref}
\usepackage{verbatim}

\begin{document}
\title{Quadratic Dirac fermions and spin-Chern topology in two-dimensional antiferromagnetic CrTe}

\author{Zhi-Hua Yan}
\affiliation{School of Physics, Northwest University, Xi'an 710127, China}

\author{Si Li}
\email{sili@nwu.edu.cn}
\affiliation{School of Physics, Northwest University, Xi'an 710127, China}
\affiliation{Shaanxi Key Laboratory for Theoretical Physics Frontiers, Xi'an 710127, China}
\affiliation{Peng Huanwu Center for Fundamental Theory, Xi'an 710127, China}
\affiliation{Fundamental Discipline Research Center for Quantum Science and Technology of Shaanxi Province, Xi'an 710127, China}

\begin{abstract}
The interplay between magnetic order and band topology has attracted considerable interest in condensed-matter physics. Here, based on first-principles calculations and theoretical analysis, we identify monolayer CrTe as a promising antiferromagnetic material hosting quadratic Dirac points (QDPs) and nontrivial spin-Chern topology. Our results establish monolayer CrTe as a two-dimensional antiferromagnet with a high Néel temperature. In the absence of spin-orbit coupling (SOC), the combined \(\mathcal{PT}\) symmetry enforces doubly degenerate bands, giving rise to a fourfold-degenerate QDP at the Brillouin-zone center. A symmetry-constrained \(k\cdot p\) model captures its quadratic dispersion and reveals a total pseudospin winding number of \(-4\). Uniaxial tensile strain breaks the fourfold rotational symmetry and splits the QDP into two linearly dispersing Dirac points, each carrying a total winding number of \(-2\). Upon including SOC, the QDP is gapped, transforming the system into a spin-Chern topological insulator with a nontrivial spin Chern number of \(C_s=1\). Furthermore, gapless counterpropagating edge modes emerge for the \((110)\) edge termination. The system also exhibits a nearly quantized intrinsic spin Hall conductivity within the bulk gap. Our findings establish monolayer CrTe as a promising platform for exploring antiferromagnetic quadratic Dirac fermions, nontrivial spin-Chern topology, and potential applications in quantum spintronic devices.
\end{abstract}

\maketitle

\section{Introduction}
Magnetic topological insulators and semimetals provide a versatile platform for exploring nontrivial band topology in magnetic systems with broken time-reversal symmetry \cite{tokura2019magnetic,xu2020high,frey2020high,elcoro2021magnetic,bernevig2022progress,chen2025unconventional,huang2026prediction}. In particular, antiferromagnetic (AFM) topological materials are of considerable interest because they combine nontrivial electronic topology with compensated magnetic order. The concept of antiferromagnetic topological insulators (AFTIs) was initially established in three-dimensional systems, where combined antiunitary symmetries can protect nontrivial topological phases \cite{Mong2010,Fang2013,Liu2014}. A prominent example is the intrinsic magnetic topological insulator MnBi\(_2\)Te\(_4\), whose antiferromagnetic topological properties have been theoretically predicted and experimentally demonstrated \cite{Zhang2019,li2019intrinsic,Otrokov2019a,otrokov2019prediction}. Recently, several two-dimensional AFTI candidates have been theoretically predicted, including intrinsic AFM \(X\mathrm{Mn}Y\) (\(X=\mathrm{Sr},\mathrm{Ba}\); \(Y=\mathrm{Sn},\mathrm{Pb}\)) compounds  \cite{niu2020antiferromagnetic}, as well as AFM \(X_3\mathrm{MnN}_3\) bilayers, Fe\(_2\)BrMgP monolayers, and TiTe bilayers \cite{Zou2022,Xue2023}. These developments motivate the search for new two-dimensional antiferromagnets with unconventional band topology and tunable topological phases.

In topological semimetals, band crossings near the Fermi level determine the low-energy electronic properties and can host quasiparticles with nontrivial pseudospin textures and unconventional physical properties \cite{Chiu2016,Bansil2016,Armitage2018,Lv2021}. In conventional Weyl and Dirac semimetals, these crossings typically form twofold-degenerate Weyl points and fourfold-degenerate Dirac points, respectively, around which the electronic bands exhibit linear dispersions \cite{Wan2011,murakami2007phase,Young2012,Wang2012a,Wang2012b}. Beyond these conventional linear crossings, crystalline symmetries can also protect nodal points with higher-order dispersions. In particular, quadratic band-crossing points (QBCPs), characterized by quadratic energy dispersions in momentum space, have been proposed in several materials, including bilayer graphene \cite{Castro2009,McCann2006}, blue phosphorene oxide \cite{zhu2016blue}, monolayer $\text{Na}_2\text{O}$ and $\text{K}_2\text{O}$ \cite{hua2020tunable}, and $\text{Si/Bi}$ heterostructures \cite{zhao2022two}. The QBCPs can exhibit nontrivial pseudospin textures with finite winding numbers \cite{Sun2009QBCP,Montambaux2018}, providing a distinct topological characterization of these higher-order band crossings.

Despite these advances, quadratic band crossings in magnetic materials, particularly in antiferromagnets, remain relatively unexplored. Antiferromagnetic order introduces additional magnetic symmetries that can enforce unconventional band degeneracies and provide new opportunities for realizing and manipulating quadratic nodal structures. Furthermore, spin-orbit coupling (SOC) can introduce symmetry-allowed mass terms that gap these crossings, potentially transforming a topological semimetal into a topological insulator. Exploring the interplay among magnetic symmetry, quadratic band crossings, and SOC therefore provides an opportunity to uncover unconventional topological phases and their tunability in two-dimensional antiferromagnetic materials.

In this work, combining first-principles calculations with theoretical analysis, we identify monolayer CrTe as a promising antiferromagnetic material hosting a quadratic Dirac point (QDP) and a nontrivial spin-Chern insulating phase. Our calculations reveal a stable antiferromagnetic ground state with a high Néel temperature. In the absence of SOC, the combined \(\mathcal{PT}\) symmetry enforces doubly degenerate bands, giving rise to a fourfold-degenerate QDP at the Brillouin-zone center, characterized by a total pseudospin winding number of \(-4\). We further demonstrate that uniaxial tensile strain breaks the fourfold rotational symmetry and splits the QDP into two symmetry-related linear Dirac points, each carrying a total winding number of \(-2\). Upon including SOC, the QDP is gapped, driving the system into a spin-Chern topological insulating phase with a nontrivial spin Chern number of \(C_s=1\). The nontrivial topology is further manifested by gapless counterpropagating edge states for the \((110)\) edge termination and a nearly quantized intrinsic spin Hall conductivity within the bulk gap.  These findings deepen our understanding of the interplay between magnetic order and band topology, establishing monolayer CrTe as a promising platform for quadratic Dirac fermions, nontrivial spin-Chern topology, and future quantum spintronic devices.

\section{Crystal structure and antiferromagnetic order}
\begin{figure}[tbp]
	\includegraphics[width=8.6cm]{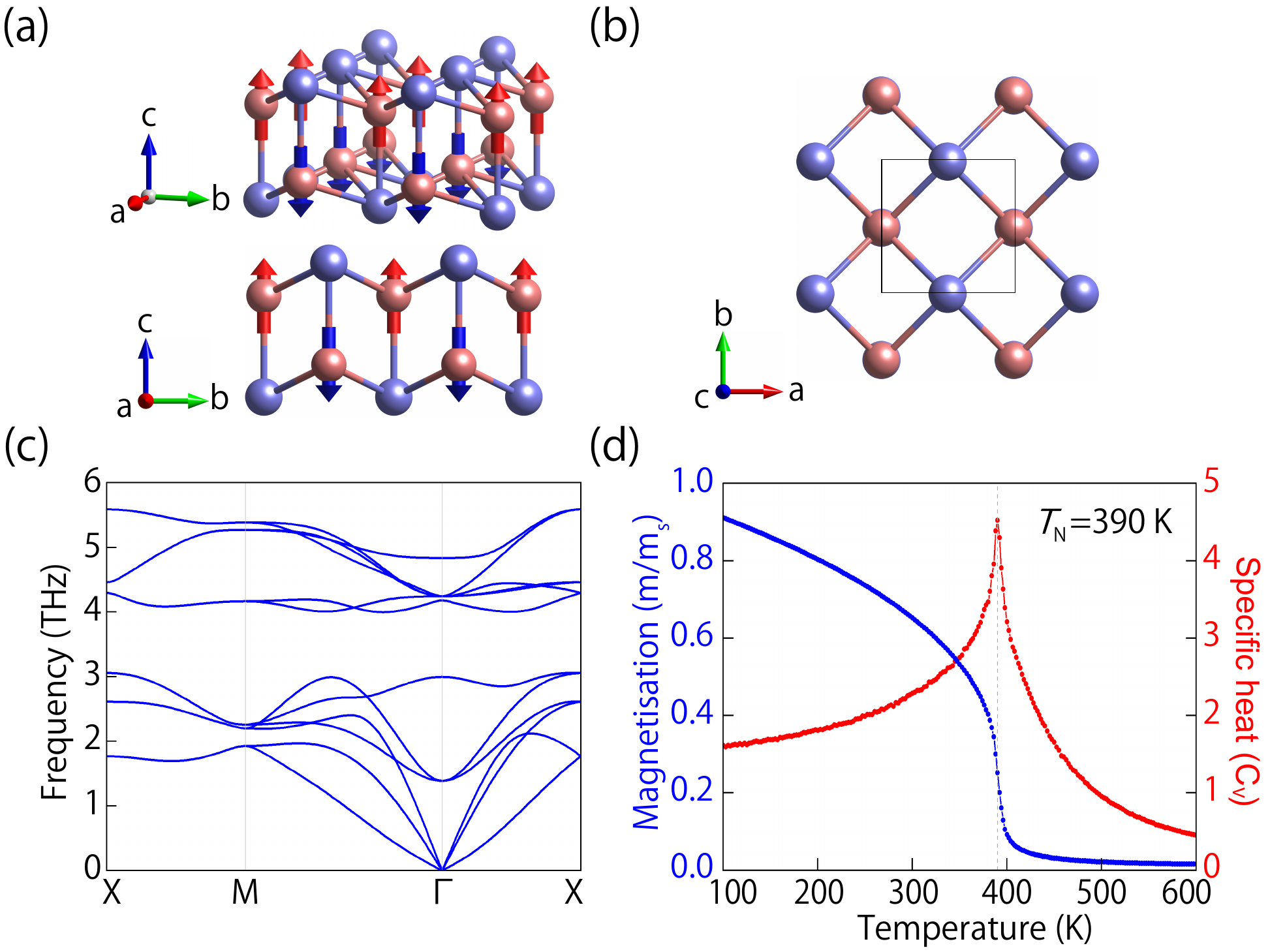}
	\caption{(a) Side and (b) top views of the crystal structure of monolayer CrTe. (c) Phonon dispersion spectrum of monolayer CrTe. (d) Temperature dependence of the normalized average magnetic moment (blue curve) and specific heat (red curve) of monolayer CrTe.
		\label{fig1}}
\end{figure}

Figures~\ref{fig1}(a) and (b) depict the atomic configuration of the monolayer CrTe, which features a two-dimensional tetragonal lattice composed of two buckled sublayers interconnected by Cr--Te bonds.  From our calculation, the optimized lattice constant is 3.797 \AA. The system crystallizes in the space group $P4/nmm$ (No. 129) with $D_{4h}$ point group symmetry, and the generators are $
\{C_{4z}^{+}|000\},
\left\{C_{2x}\middle|\frac{1}{2}\frac{1}{2}0\right\},
\left\{\mathcal{I}\middle|\frac{1}{2}\frac{1}{2}0\right\}$. To assess its structural stability, we first calculated the phonon dispersion relations, as presented in Fig.~\ref{fig1}(c). The complete absence of imaginary frequency modes confirms the dynamical stability of the CrTe monolayer.

We next investigate the magnetic properties of monolayer CrTe, in which the partially filled Cr $3d$ orbitals give rise to local magnetic moments. To find its ground state magnetic ordering, we
compare calculated energies for various magnetic configurations that are typically tested on a tetragonal lattice, including ferromagnetic (FM), A-type antiferromagnetic (AFM1), G-type antiferromagnetic (AFM2), and stripe-type antiferromagnetic (AFM3) configurations, as shown in the Supplemental
Material (SM)~\cite{SM}. The calculation result is shown in Table \ref{table1}. One observes that for all the magnetic configurations considered, the AFM1 configuration [as shown in Fig.~\ref{fig1}(a)] has the lowest energy. Thus, the ground state of monolayer CrTe has magnetic ordering of AFM1 type. Our calculation also shows that the magnetic moment is mainly on the Cr site, as expected, and has a magnitude $\sim3.86~\mu_B$.  Taking SOC into account, we further calculate the magnetic anisotropy energy (MAE), \(E_{\mathrm{MAE}}\). Our results reveal that the AFM1 configuration with an out-of-plane magnetization direction is the most energetically favorable magnetic ground state in monolayer CrTe.

We further estimate the Néel temperature $T_N$ of the AFM1 ground state using Monte Carlo (MC) simulations based on an effective spin Hamiltonian~\cite{evans2014atomistic}:
\begin{equation}\label{Heisenberg}
	H=-\sum_{ i, j} J_{i j} \bm{S}_{i} \cdot \bm{S}_{j}-K\sum_{i}\left(S_{i}^{z}\right)^{2},
\end{equation}
where $\bm S_i$ is the normalized spin vector on the Cr site $i$, $J_{ij}$ is the exchange coupling constant between sites $i$ and $j$, and $K$ is the site anisotropy strength. All model parameters are extracted from first-principles calculations. The nearest-neighbor $J_1$, next-nearest-neighbor $J_2$, and third-nearest-neighbor $J_3$ exchange interaction parameters, along with the magnetic anisotropy constant $K$, are calculated to be $J_1 = -2.134 \times 10^{-21}\,\mathrm{J}$, $J_2 = 3.577 \times 10^{-22}\,\mathrm{J}$, $J_3 = 3.156 \times 10^{-21}\,\mathrm{J}$, and $K = 2.483 \times 10^{-22}\,\mathrm{J}$, respectively. The Néel temperature is determined from the temperature dependence of the mean sublattice magnetization, as shown in Fig.~\ref{fig1}(d). Monte Carlo simulations predict a Néel temperature of approximately 390 K for monolayer CrTe, highlighting its potential for realizing robust antiferromagnetic order above room temperature. 

\begin{table*}[htbp]
\caption{Calculated structural and magnetic properties of monolayer CrTe, including the optimized lattice constant $a$ (\AA), relative energies of the AFM1 state with respect to the FM, AFM2, and AFM3 configurations (eV per magnetic supercell), and the magnetocrystalline anisotropy energy (MAE), $\Delta E_{\mathrm{MAE}}=E_{[100]}-E_{[001]}$, calculated with SOC (meV per primitive cell).}
	\begin{ruledtabular}
		\begin{tabular}{cccccc}
	System & $a$ (\AA) &
	$\Delta E_{\mathrm{AFM1-FM}}$ (eV) &
	$\Delta E_{\mathrm{AFM1-AFM2}}$ (eV) &
	$\Delta E_{\mathrm{AFM1-AFM3}}$ (eV) &
	$\Delta E_{\mathrm{MAE}}$ (meV) \\
	\hline
	CrTe & 3.797 & $-0.4261$ & $-0.2845$ & $-0.8790$ & $1.553$
\end{tabular}\label{table1}
	\end{ruledtabular}
\end{table*}

\section{Quadratic Dirac point without spin-orbit coupling}
\begin{figure*}[htbp]
	\includegraphics[width=15cm]{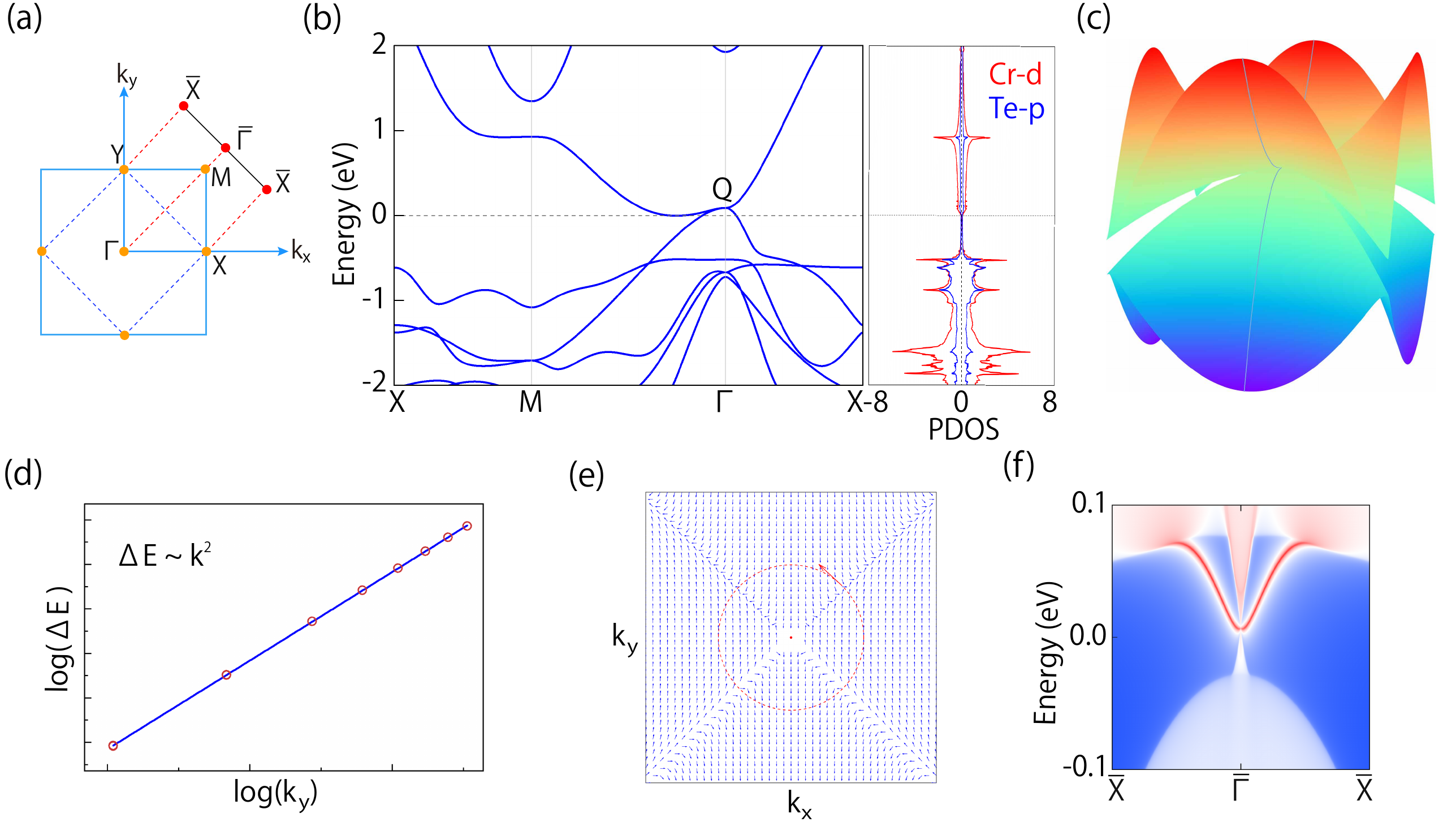}
	\caption{(a) Bulk Brillouin zone and projected edge Brillouin zone along the [$\bar{1}1$0] direction, with high-symmetry points labeled. (b) Calculated band structure and projected density of states (PDOS) of monolayer CrTe in the AFM1 ground-state configuration. (c) Band dispersion around the QDP at the $\Gamma$ point. (d) Band splitting as a function of the momentum displacement from the QDP, plotted on a log-log scale. The slope of two confirms the quadratic dispersion. (e) Pseudospin texture around the QDP for spin-up channel based on first-principle calculation. (f) Edge-state spectrum of monolayer CrTe along the [$\bar{1}1$0] direction.}
	\label{fig2}
\end{figure*}

We first investigate the electronic structure of monolayer CrTe without SOC. Figure~\ref{fig2}(b) shows the calculated band structure of the AFM1 ground state, together with the corresponding projected density of states (PDOS). The electronic states near the Fermi level are predominantly contributed by Cr-\(3d\) and Te-\(p\) orbitals. The system exhibits semimetallic behavior, with the valence and conduction bands touching at the \(\Gamma\) point [Fig.~\ref{fig2}(b)]. Since the magnetic structure preserves \(\mathcal{PT}\) symmetry, with \((\mathcal{PT})^2=-1\) for spinful electrons, all bands are doubly degenerate throughout the Brillouin zone. Consequently, the band crossing at \(\Gamma\), which we denote by \(Q\), is fourfold degenerate. In the absence of SOC, the two spin channels are decoupled. Within each spin channel, the two crossing orbital bands at \(Q\) transform according to the \(\Gamma_5^{-}\) irreducible representation of the spinless orbital sector, forming a two-dimensional orbital multiplet described by the corresponding \(\Gamma_5^{-}\) corepresentation of the magnetic little group. Notably, as shown in Fig.~\ref{fig2}(c), both the conduction and valence bands exhibit approximately quadratic dispersions along the two in-plane momentum directions near $Q$, indicating the presence of a QDP.

To quantitatively characterize the band dispersion near $Q$, we calculate the energy splitting between the two crossing bands as a function of the momentum displacement from the nodal point. As shown in Fig.~\ref{fig2}(d), the band splitting exhibits a clear quadratic dependence on momentum, confirming the quadratic nature of the band crossing. We further investigate the topological properties of the QDP by examining its pseudospin texture and calculating the corresponding winding number based on first-principles calculations~\cite{Park2011,Montambaux2018}. As shown in Fig.~\ref{fig2}(e), the pseudospin vector exhibits a characteristic double-winding texture around the QDP, completing two full rotations along a closed contour enclosing the crossing point. The calculated winding number for the spin-up channel is $w_\uparrow=-2$. Owing to the \(\mathcal{PT}\) symmetry, the spin-down channel exhibits the same winding number, $w_\downarrow=-2$, yielding a total winding number of $W=w_\uparrow+w_\downarrow=-4$. These results establish the nontrivial topological character of the QDP and identify it as a topologically charged quadratic band crossing.

To gain further insight into the low-energy electronic properties of the QDP, we construct a symmetry-constrained $k\cdot p$ effective Hamiltonian in the orbital-pseudospin basis for a single spin channel (spin-up). Retaining terms up to second order in momentum, the effective Hamiltonian takes the form
\begin{equation}
	H_{\uparrow}(\mathbf k)=
	\alpha(k_x^2+k_y^2)\tau_0+
	\beta(k_x^2-k_y^2)\tau_z+
	\gamma k_xk_y\tau_x,
	\label{H1}
\end{equation}
where \(\tau_i\) are Pauli matrices acting on the two crossing orbital states, and the energy zero is set at the degeneracy point. The first term describes the overall dispersion and particle-hole asymmetry, whereas the remaining terms determine the orbital-pseudospin texture and the quadratic band touching. The symmetry constraints forbid all terms linear in momentum, making the quadratic terms the leading-order contributions to the effective Hamiltonian. By fitting this model to the first-principles band structure, we obtain $\alpha=-2.908$~eV\,\AA$^2$, $\beta=15.285$~eV\,\AA$^2$, and $\gamma=2.259$~eV\,\AA$^2$. The details of the fitting procedure and the comparison with the first-principles band structure are provided in the SM~\cite{SM}. The resulting $k\cdot p$ bands reproduce the first-principles dispersions around $\Gamma$   remarkably well.

The spin-down Hamiltonian is related to the spin-up Hamiltonian through \(\mathcal{PT}\) symmetry, which interchanges the two spin channels. In the chosen orbital basis, this symmetry relation reads \(H_{\downarrow}(\mathbf k)=H_{\uparrow}^{*}(\mathbf k)\). Since the Hamiltonian in Eq.~(\ref{H1}) is real, the two spin-resolved Hamiltonians are identical. Consequently, the full Hamiltonian describing the fourfold-degenerate QDP at \(\Gamma\) can be expressed as
\begin{equation}
	H_{\mathrm Q}(\mathbf k)
	=H_{\uparrow}(\mathbf k)\otimes\sigma_0,
	\label{HQ}
\end{equation}
where \(\sigma_0\) is the identity matrix in spin space.

The winding number of the QDP obtained from first-principles calculations can be further corroborated using the effective \(k\cdot p\) model.
Rewriting the spin-up Hamiltonian in Eq.~(\ref{H1}) as \(H_{\uparrow}=\epsilon_0(\mathbf k)\tau_0+\mathbf d(\mathbf k)\cdot\boldsymbol{\tau}\), we obtain the pseudospin vector
\begin{equation}
	\mathbf d(\mathbf k)=
	\big(\gamma k_xk_y,\,0,\,\beta(k_x^2-k_y^2)\big).
\end{equation}
Accordingly, the corresponding winding number is defined as~\cite{chern2012spontaneous,Montambaux2018}
\begin{equation}
	w_\uparrow=\frac{1}{2\pi}\oint_C d\mathbf{k}\cdot
	\nabla_{\mathbf{k}}\arg[d_x(\mathbf{k})+id_z(\mathbf{k})],
	\label{eq:winding}
\end{equation}
where \(C\) is a counterclockwise closed loop enclosing the band-crossing point. This integer invariant characterizes the signed number of times the pseudospin vector winds around the origin as the momentum traverses \(C\). To evaluate \(w_\uparrow\), we parameterize the integration path as \(k_x=k\cos\theta\) and \(k_y=k\sin\theta\), yielding
\begin{equation}
	d_x+id_z=\frac{k^2}{2}
	\left(\gamma\sin2\theta+2i\beta\cos2\theta\right).
\end{equation}
As \(\theta\) varies from \(0\) to \(2\pi\), the pseudospin vector winds twice clockwise around the origin for \(\beta\gamma>0\). The resulting winding number is thus
\begin{equation}
	w_\uparrow=-2\,\mathrm{sgn}(\beta\gamma)=-2,
\end{equation}
where the last equality follows from the fitted parameters. Since the two spin-resolved Hamiltonians are identical, the spin-down sector carries the same winding number, \(w_\downarrow=w_\uparrow=-2\). Therefore, the total winding number of the fourfold-degenerate QDP, defined as the sum of the contributions from the two decoupled spin sectors, is
\begin{equation}
	W_\Gamma=w_\uparrow+w_\downarrow=-4.
\end{equation}
This result is consistent with the first-principles calculations.

Finally, we investigate the edge spectrum of the magnetic QDP semimetal. As shown in Fig.~\ref{fig2}(f), the calculated edge spectrum for an edge along the \([\bar{1}10]\) direction exhibits an edge-localized band that extends across the entire edge Brillouin zone and connects to the projected QDP.

\begin{figure}[htbp]
	\includegraphics[width=8.6cm]{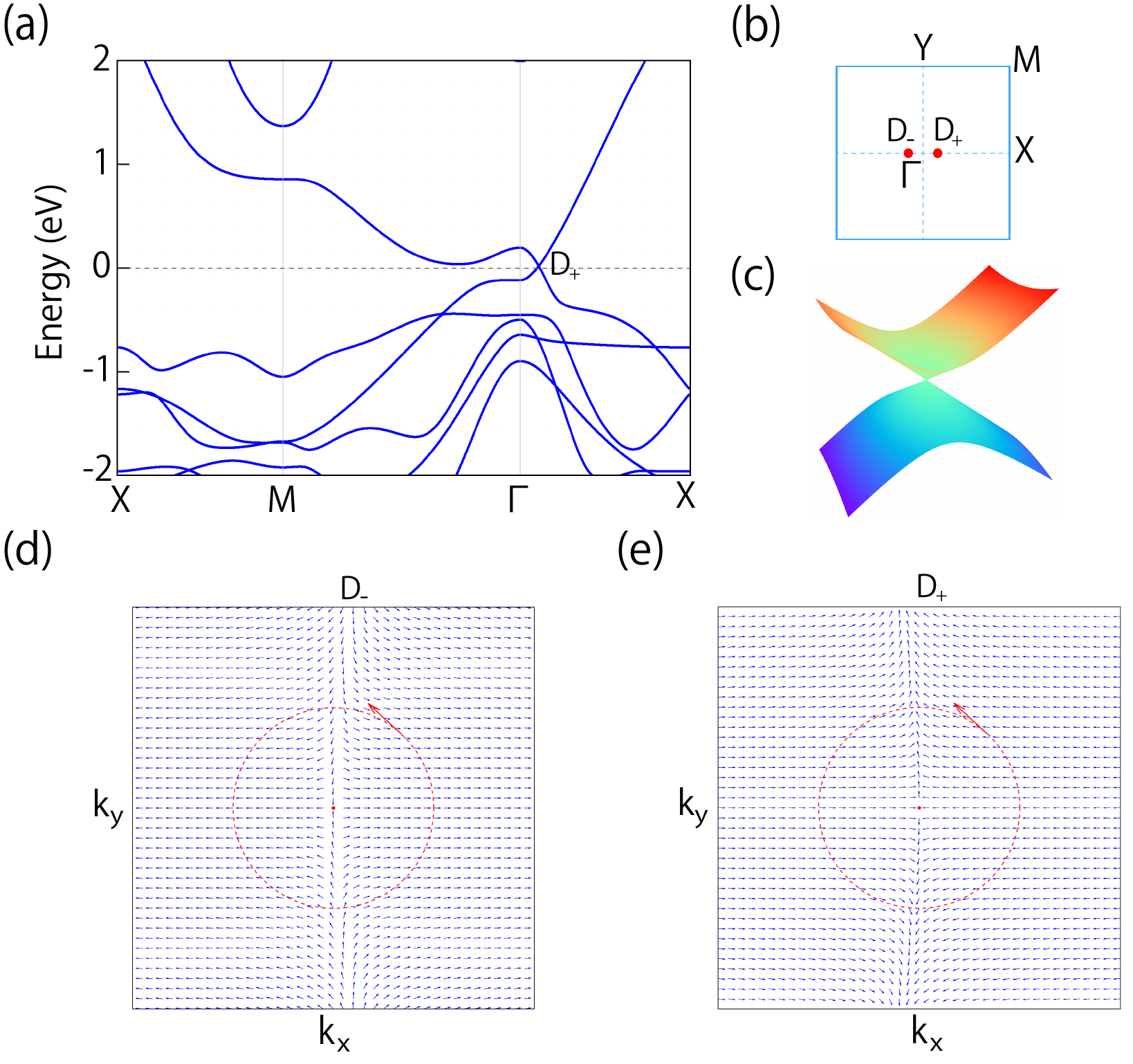}
	\caption{(a) Electronic band structure of monolayer CrTe and (b) schematic distribution of two Dirac points along the $\Gamma$–$X$ path under $3\%$ uniaxial strain along the $a$ axis. (c) Band dispersion around the Dirac point $D_+$. (d), (e) Pseudospin textures around the Dirac points $D_-$ and $D_+$, respectively, for one spin channel, obtained from the effective Hamiltonian in Eq.~(\ref{HD}).}
	\label{fig3}
\end{figure}

We further demonstrate that the QDP can be split into two linearly dispersing Dirac points by applying uniaxial tensile strain. Specifically, a 3\% tensile strain along the \(x\) direction breaks the fourfold rotational symmetry \(\{C_{4z}^{+}|000\}\), thereby lifting the quadratic band touching at \(\Gamma\). As shown in Fig.~\ref{fig3}(a)--(c), two symmetry-related linear band crossings emerge at
\begin{equation}
	D_\eta=(\eta k_{\mathrm D},0),\qquad \eta=\pm1,
\end{equation}
along the \(\Gamma\)-\(X\) direction. These two Dirac points are related by the remaining twofold rotational symmetry \(\{C_{2z}|000\}\). Figures~\ref{fig3}(d) and (e) show the pseudospin textures around the two Dirac points in the spin-up channel. The calculated winding numbers are $w_{D_+}^{\uparrow}=w_{D_-}^{\uparrow}=-1$, indicating that the two Dirac points carry identical pseudospin winding numbers. Owing to the $\mathcal{PT}$ symmetry, the spin-down channel exhibits the same winding numbers, $w_{D_+}^{\downarrow}=w_{D_-}^{\downarrow}=-1$. Consequently, each fourfold-degenerate Dirac point carries a total winding number of $W_{D_\eta}=w_{D_\eta}^{\uparrow}+w_{D_\eta}^{\downarrow}=-2$. The total winding number of the two Dirac points is therefore
\begin{equation}
	W_{D_+}+W_{D_-}=W_\Gamma=-4,
\end{equation}
demonstrating that the total winding number is conserved during the strain-induced splitting of the QDP. Thus, uniaxial tensile strain transforms the original fourfold-degenerate QDP into two symmetry-related fourfold-degenerate linear Dirac points carrying identical winding numbers, while preserving the total topological winding number. This provides an effective route to engineering the nodal structure through lattice-symmetry breaking.

The Dirac model constrained by symmetry around $D_\eta$ can be
obtained to linear order as
\begin{equation}
	H_{D_\eta}(\mathbf q)=
	\left(
	\eta v_0q_x\tau_0+
	\eta v_1q_x\tau_z+
	\eta v_2q_y\tau_x
	\right)\otimes\sigma_0,
	\label{HD}
\end{equation}
where \(v_0\), \(v_1\), and \(v_2\) are real-valued model parameters, and \(\tau_i\) and \(\sigma_i\) denote the Pauli matrices in the orbital and spin subspaces, respectively. The first term describes the tilt of the Dirac cones, whereas the remaining terms determine their linear pseudospin dispersion. Fitting the effective model to the first-principles band structure yields $v_0=-0.457$~eV\,\AA, $v_1=3.432$~eV\,\AA, $v_2=0.339$~eV\,\AA. Details of the fitting procedure and a comparison between the fitted and first-principles band structures are provided in the SM~\cite{SM}.  Since the tilt term is proportional to the identity matrix in the orbital subspace, it does not affect the eigenstates or the winding number.

Using the same winding-number convention as in Eq.~(\ref{eq:winding}), the winding number associated with each Dirac point in an individual spin channel is given by
\begin{equation}
	w_{D_\eta}^{s}
	=-\mathrm{sgn}(v_1v_2),
	\qquad s=\uparrow,\downarrow.
\end{equation}
For the present model parameters, $v_1v_2>0$, yielding $w_{D_\eta}^{s}=-1$ for both spin channels and both Dirac points. Since the two spin channels remain degenerate, the total winding number associated with each fourfold-degenerate Dirac point is
\begin{equation}
	W_{D_\eta}
	=w_{D_\eta}^{\uparrow}+w_{D_\eta}^{\downarrow}
	=-2\mathrm{sgn}(v_1v_2)=-2.
\end{equation}
These results are consistent with the first-principles calculations and provide further confirmation of the conservation of the total winding number during the strain-induced splitting of the QDP.

\section{Spin-orbit-induced gap and antiferromagnetic topology}

\subsection{SOC-induced gap and effective Hamiltonian}

\begin{figure*}[htbp]
	\includegraphics[width=15cm]{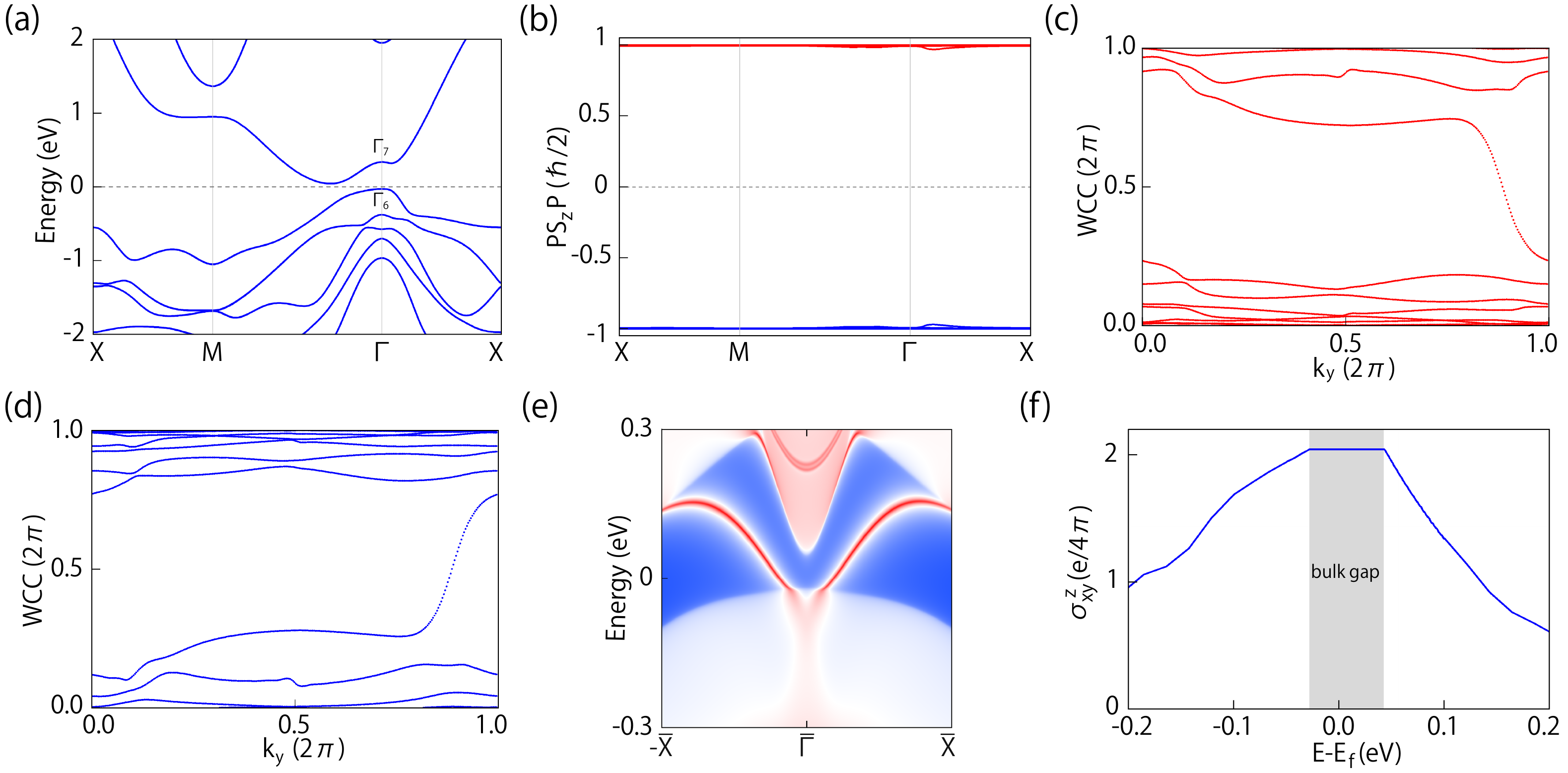}
	\caption{(a) Band structure of monolayer CrTe with SOC. (b) Projected-spin spectrum obtained from the eigenvalues of the projected spin operator $P S_z P$. (c), (d) Spin-resolved Wilson-loop spectra for the positive- and negative-eigenvalue subspaces of $P S_z P$, respectively. The corresponding Wannier charge centers (WCCs) of all Wannier bands are plotted as functions of $k_y$. (e) Edge-state spectrum of monolayer CrTe along the [$\bar{1}1$0] direction in the presence of SOC. (f) Intrinsic spin Hall conductivity $\sigma_{xy}^{z}$ as a function of the chemical potential.}
	\label{fig4}
\end{figure*}

We now investigate the electronic structure of monolayer CrTe in the presence of SOC. Although the antiferromagnetic order breaks inversion $\mathcal {P}$ and time-reversal $\mathcal {T}$ symmetries individually, their combined symmetry \(\mathcal{PT}\) is preserved. Since \((\mathcal{PT})^2=-1\) for spinful electrons, all bands remain doubly degenerate throughout the Brillouin zone. Upon inclusion of SOC, the QDP at $\Gamma$ is gapped, transforming the semimetal into an indirect-gap semiconductor with a global band gap of approximately 71 meV, where the valence band maximum lies at $\Gamma$ and the conduction band minimum along the $\Gamma$–$M$ path [Fig.~\ref{fig4}(a)]. The valence and conduction bands at $\Gamma$ transform according to the double-group irreducible representations $\Gamma_6$ and $\Gamma_7$, respectively.

To elucidate the mechanism underlying the SOC-induced gap opening, we construct a low-energy effective Hamiltonian around \(\Gamma\). In the orbital and spin basis, the leading SOC contributions allowed by the crystal and magnetic symmetries take the form
\begin{align}
	H_{\mathrm{SOC}}(\mathbf k)
	={}&[m+A(k_x^2+k_y^2)]\tau_y\sigma_z
	\nonumber\\
	&+B\tau_y(k_y\sigma_x-k_x\sigma_y),
	\label{eq:HSOC}
\end{align}
where \(\tau_i\) and \(\sigma_i\) are Pauli matrices acting on the orbital and spin subspaces, respectively, and $m$, $A$ and $B$ are parameters. The full effective Hamiltonian is therefore
\begin{equation}
	H_{\mathrm s}(\mathbf k)
	=H_{\mathrm Q}(\mathbf k)+H_{\mathrm{SOC}}(\mathbf k),
	\label{eq:Hs}
\end{equation}
At the \(\Gamma\) point, the SOC Hamiltonian reduces to the mass term \(m\tau_y\sigma_z\), which anticommutes with the two momentum-dependent pseudospin terms in the original QDP Hamiltonian. Consequently, a finite \(m\) opens a gap of \(2|m|\) at \(\Gamma\). The momentum-dependent SOC terms further modify the spin-orbital texture away from the zone center. By fitting the effective Hamiltonian to the first-principles band structure, we obtain $m=0.184$~eV, $A=-5.684$~eV\,\AA$^2$, and $B=0.717$~eV\,\AA. We emphasize that the direct gap at \(\Gamma\), \(2|m|\), is not necessarily identical to the global band gap of approximately \(71\) meV obtained from the full Brillouin-zone band structure.

\subsection{Spin-resolved topology and spin Chern number}

Having established the SOC-induced insulating phase, we next characterize its bulk topology. Since SOC generally mixes spin components, \(S_z\) is not necessarily a conserved quantity, and the occupied bands cannot, in general, be classified into exact spin-up and spin-down eigenstates. Nevertheless, a well-defined spin-resolved topological characterization can be constructed using the projected spin operator \(P_{\mathrm{occ}}S_zP_{\mathrm{occ}}\), following the framework developed in Refs.~\cite{Prodan2009,lin2024spin,sheng2026three}.
Specifically, we define the projected spin operator as
\begin{equation}
	S_z^{\mathrm P}(\mathbf k)
	=P_{\mathrm{occ}}(\mathbf k)S_zP_{\mathrm{occ}}(\mathbf k),
	\label{eq:projectedspin}
\end{equation}
where \(P_{\mathrm{occ}}(\mathbf k)\) is the projector onto the occupied Bloch states and \(S_z=(\hbar/2)\sigma_z\) is the spin operator. The eigenvalues of \(S_z^{\mathrm P}(\mathbf k)\) define the projected-spin spectrum, which provides a gauge-invariant characterization of the spin-resolved electronic structure. If this spectrum exhibits a finite gap separating its positive- and negative-eigenvalue branches throughout the Brillouin zone, the occupied subspace can be continuously decomposed into two spin-resolved subspaces, denoted by \(P_+(\mathbf k)\) and \(P_-(\mathbf k)\), respectively. The spin spectrum obtained from the eigenvalues of the
projected spin matrix \(S_z^{\mathrm P}(\mathbf k)\) is shown in Fig.~\ref{fig4}(b).
We then calculate the spin-resolved Wannier charge centers (WCCs) by constructing Wilson loops separately within the \(P_+\) and \(P_-\) subspaces. Specifically, the eigenphases of the corresponding Wilson-loop matrices determine the spin-resolved WCC spectra, whose winding numbers yield the Chern numbers \(C_+\) and \(C_-\) of the two projected-spin sectors. Following the convention of Ref.~\cite{sheng2026three}, we define the spin Chern number as
\begin{equation}
	C_s=\frac{C_+-C_-}{2}.
	\label{Cs}
\end{equation}
Our spin-resolved WCC calculations yield \(C_+=+1\) and \(C_-=-1\), as shown in Fig.~\ref{fig4}(c) and (d), giving $C_s=1$.
The opposite Chern numbers of the two projected-spin sectors are consistent with their symmetry-related character under \(\mathcal{PT}\), which also ensures a vanishing total charge Chern number, \(C=C_++C_-=0\). The nonzero spin Chern number thus establishes the nontrivial spin-resolved topology of the SOC-induced insulating phase in monolayer CrTe. Importantly, this characterization does not require the conservation of \(S_z\), but relies on the persistence of the projected-spin gap. The resulting phase can therefore be regarded as an AFTI with a nontrivial spin Chern number.

A distinctive feature of the topologically nontrivial character in an AFTI is the presence of edge states at sample boundaries. To confirm this, we examined semi-infinite $\mathrm{CrTe}$ monolayers with a $(110)$ termination along the $[\bar{1}10]$ direction. In the calculated edge spectrum shown in Fig.~\ref{fig4}(e), one observes a pair of counterpropagating edge-state branches that traverse the bulk band gap and cross at the center of the one-dimensional Brillouin zone, $\bar{\Gamma}$.

\subsection{Spin Hall response}
As an additional characterization of the spin-dependent transport properties, we evaluate the intrinsic spin Hall conductivity using the Kubo linear-response formalism \cite{Sinova2004,Murakami2004}
\begin{equation}
	\sigma_{xy}^{z}
	=e\hbar\int_{\mathrm{BZ}}\frac{d^2k}{(2\pi)^2}
	\sum_n f_{n\mathbf k}\,
	\Omega_{n,xy}^{z}(\mathbf k),
	\label{eq:shc}
\end{equation}
where the spin Berry curvature is given by
\begin{equation}
	\Omega_{n,xy}^{z}(\mathbf k)
	=-2\,\mathrm{Im}
	\sum_{m\ne n}
	\frac{
		\langle\psi_{n\mathbf k}|J_x^z|\psi_{m\mathbf k}\rangle
		\langle\psi_{m\mathbf k}|v_y|\psi_{n\mathbf k}\rangle
	}{
		(\varepsilon_{n\mathbf k}-\varepsilon_{m\mathbf k})^2
	}.
	\label{eq:spinberry}
\end{equation}
Here, $J_x^z=\frac{\hbar}{4}\{\sigma_z,v_x\}$ is the conventional spin-current operator, $v_x$ is the velocity operator. Furthermore, $\varepsilon_{n\mathbf{k}}$ and $|\psi_{n\mathbf{k}}\rangle$ are the eigenvalues and eigenstates of the Bloch Hamiltonian, respectively, $n$ and $m$ label the electronic bands, $f_{n\mathbf{k}}$ is the Fermi–Dirac distribution function, and BZ denotes the first Brillouin zone. 
As shown in Fig.~\ref{fig4}(f), the calculated SHC exhibits a nearly quantized plateau at approximately $2.05(e/4\pi)$ within the bulk band gap. We emphasize that, in the presence of SOC, the SHC defined in terms of the conventional spin-current operator is not generally quantized because \(S_z\) is no longer a conserved quantity. This is in contrast to the spin Chern number, which remains quantized provided that both the bulk energy gap and the projected-spin gap remain open. The nearly quantized spin Hall response, together with the nontrivial spin Chern number and the gap-crossing edge states, provides further evidence for the realization of a two-dimensional antiferromagnetic quantum spin Hall insulating phase in monolayer CrTe and motivates its experimental verification.

\section{Conclusion}
In conclusion, our results reveal an intriguing interplay between quadratic band crossings, lattice symmetry breaking, and spin–orbit coupling in monolayer CrTe. In particular, uniaxial tensile strain provides an effective means of transforming the fourfold-degenerate QDP into two symmetry-related Dirac points while preserving the total pseudospin winding number. This demonstrates the possibility of controlling higher-order band crossings through symmetry engineering. The inclusion of SOC further drives the system into a nontrivial spin-Chern insulating phase, characterized by $C_s=1$, with counterpropagating edge states traversing the bulk gap. The nearly quantized spin Hall conductivity provides additional evidence of its nontrivial spin-dependent transport properties. Moreover, the predicted Néel temperature of approximately 390 K highlights the potential of monolayer CrTe for realizing robust antiferromagnetic topological phases above room temperature. These results provide insights into the interplay between magnetic order and band topology and suggest that monolayer CrTe is a promising platform for exploring quadratic Dirac fermions and nontrivial spin-Chern topology. They also highlight its potential for future quantum spintronic devices and topological spin-based technologies.

\begin{acknowledgments}
This work was supported by the Natural Science Basic Research Program of Shaanxi Province (Grant Nos. 2025JC-QYCX-007 and 2026JC-YXQN-026).
\end{acknowledgments}

%

\end{document}